# Title: How quickly can we know the final magnitude for large earthquakes?

**Authors:** Pablo Lara[1*], Paul A. Johnson[1,2], Christopher W. Johnson[1]

**Affiliations:**

[1] EES-17 National Security Earth Science, Los Alamos National Laboratory; Los Alamos, USA.

[2]GAIAnalytics; Santa Fe, USA.

*Corresponding author. Email: plara@lanl.gov

**Abstract:** Establishing the temporal scaling required to determine the final magnitude is fundamental to unraveling the earthquake physics controlling fault slip. We analyze waveforms from a global compilation of $M \geq 5.7$ earthquakes to establish when the magnitude becomes distinguishable. The first few seconds of waveforms offer little discrimination, but information emerges rapidly as rupture develops. Our time-dependent model estimates final magnitude after approximately one-third of the seismic moment has been released—well before peak moment rate. The convergence time follows the scaling expected for self-similar rupture growth and raises the possibility that the fault’s pre-existing energy landscape may constrain the eventual earthquake size. These findings identify a characteristic timescale for resolving magnitude during earthquake rupture and define the waveform observations that characterize potentially catastrophic earthquakes.

**Main Text:** Whether the final earthquake magnitude is determined at rupture onset remains unresolved. In stochastic and cascade models, similar initial ruptures can evolve into earthquakes of very different sizes as propagation and arrest depend on heterogeneous stress and fracture-energy conditions (*1-3*). Seismic observations provide support for this view. Near-source records show statistically indistinguishable initial displacement growth across a broad magnitude range (*4*), and some neighboring earthquakes produce nearly identical early waveforms despite substantially different final magnitudes (*3, 5*). Even the largest subduction earthquakes exhibit approximately magnitude-independent early moment-rate growth (*6*). These findings suggest that the earliest rupture signals may contain little information about the final earthquake magnitude.

Other observations, however, indicate that magnitude-dependent information emerges as rupture develops. Early P-wave periods and displacements exhibit relationships with final magnitude (*7-9*), while global displacement observations show increasing separation between smaller and larger earthquakes with time (*10*). Analyses of source time functions (STFs) and near-source displacements suggest that earthquakes of magnitude $7 \leq M_{\mathrm{w}} \leq 9$ can become distinguishable after approximately 10 seconds (*11*). Yet the interpretation of these signals remains contested. Early magnitude scaling can depend on measurement bandwidth and window duration (*12, 13*), and apparent differences in rupture-growth rates may reflect event-selection biases or measurements made after peak moment release (*14*). Seismogeodetic observations also reveal similar initial P-wave amplitudes among large earthquakes (*15*). Moreover, probabilistic analyses suggest that final magnitude may become reliably identifiable only after peak moment rate, while subsequent subevents remain unpredictable (*13*). Thus, although magnitude-related information accumulates during rupture, when that information becomes sufficient to constrain the final earthquake size remains unknown.

Resolving this question requires tracking the emergence of magnitude information throughout rupture. We analyze a global compilation of seismic waveforms and STFs using a multistation deep-learning framework that jointly estimates the time-evolving magnitude ($M_{\mathrm{w}}(t)$) and final magnitude ($M_{\mathrm{w}}$). The former represents the magnitude equivalent of cumulative seismic moment released with time ($t$); the latter is inferred from progressively longer waveform observations. Previous approaches have estimated earthquake magnitude from seismic waveforms (*16-18*), tracked magnitude evolution using prompt elastogravity or geodetic observations (*19-21*), or inferred final magnitude probabilistically from partial STFs and teleseismic signals (*13*). By jointly resolving cumulative moment release and the evolving estimate of final magnitude, our approach identifies when earthquake size becomes reliably distinguishable, establishes how that duration scales with magnitude, and determines how far the rupture has progressed when its eventual size becomes apparent.

## Ambiguous source scaling from initial waveform amplitudes

To examine how early observations distinguish earthquakes of different final sizes, we assemble a global database pairing earthquake STFs with corresponding three-component seismic waveforms. This study uses data from the SCARDEC catalog (*22*), U.S. Geological Survey finite-fault solutions (*23, 24*), and worldwide broadband and strong-motion networks (*25, 26*) (see Materials and Methods). The complete database contains 12,048 station–event records for 991 earthquakes with a magnitude range of $5.7 \leq M_{\mathrm{w}} \leq 9.0$ occurring from 1993 to 2025 (Fig. 1A).

A simple first measurement uses early waveform amplitudes and compares earthquakes of different final magnitude. We track the evolution of root-mean-square (RMS) acceleration for the waveforms during the first 40 seconds after the P-wave arrival (Fig. 1B). The records are grouped into 50-km hypocentral-distance bins to compare time dependent RMS at similar source-to-station distances. Despite the different eventual magnitudes, these earthquakes show no clear separation in this early amplitude measure. During the first 3 seconds the RMS acceleration curves overlap substantially across the 0–200 km distance range and no systematic separation by final magnitude is observed (fig. S1).

The observed overlap does not establish that early waveforms or source properties contain information about final magnitude. This is qualitatively equivalent with the saturation reported for early peak P-wave displacement and consistent with the known dependence on measurement-window length. Peak P-wave displacement scales log-linear with magnitude only if the measurement window is long enough to reach the final magnitude, otherwise it saturates and becomes less sensitive to magnitude (*12*). Since total rupture duration increases with magnitude, this saturation emerges gradually rather than at a sharp threshold. A short-window P-wave measurement using a scalar amplitude may constrain a lower bound on final magnitude but does not distinguish a rupture process that arrests from one that continues to increase in size.

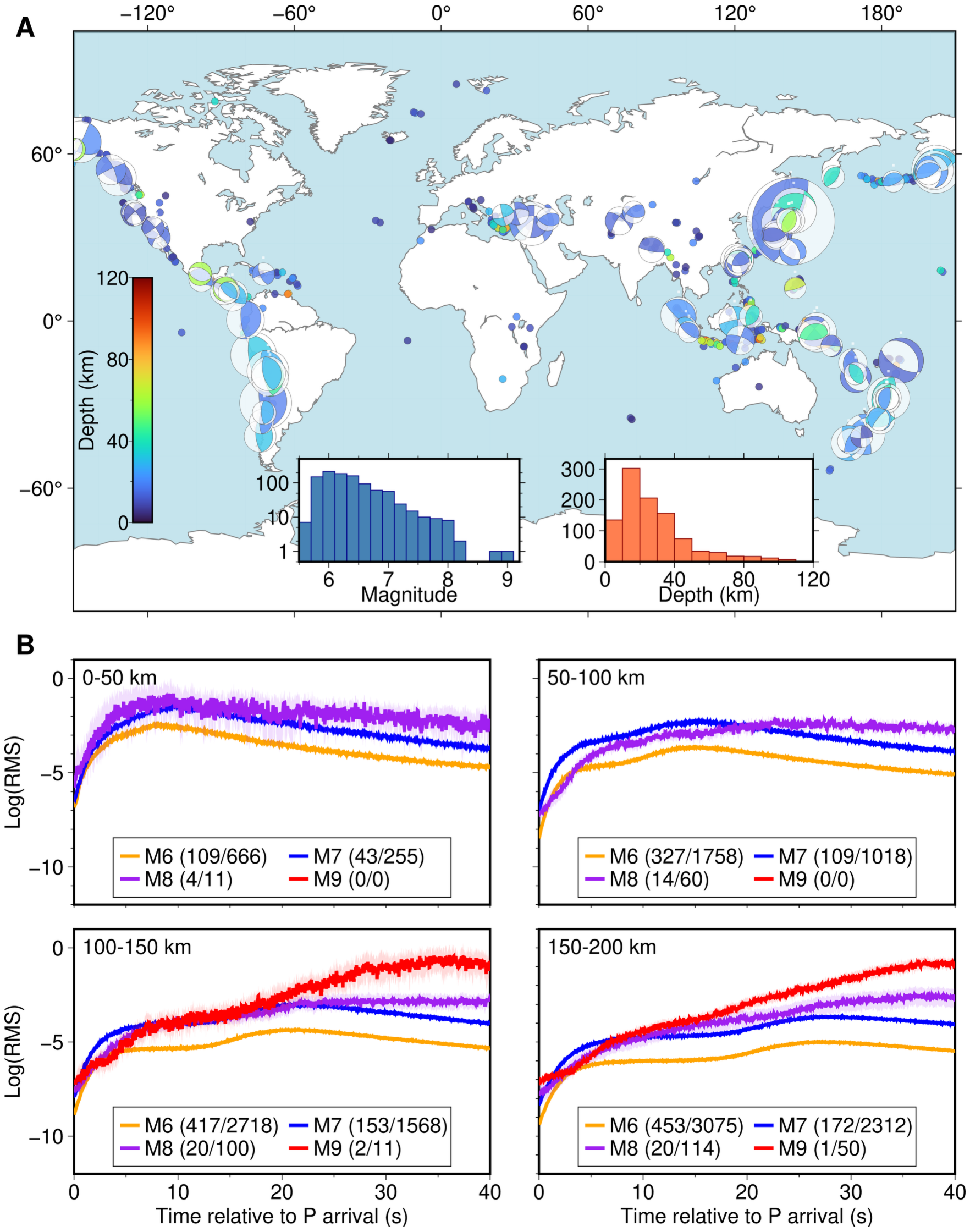

**Fig. 1. Global earthquake distribution and waveform amplitude evolution.** (**A**) Earthquake locations with color indicating the source depth. Focal mechanisms are shown for $M_{\mathrm{w}} \geq 7$ events and scaled by magnitude. The two insets show the distributions of earthquake magnitude and depth. (**B**) Mean of the instantaneous RMS acceleration across the three waveform components during the first 40 seconds after P-wave arrival shown in 50-km hypocentral-distance intervals. Orange, blue, purple, and red curves represent magnitude groups centered on $M_{\mathrm{w}}$ 6, 7, 8, and 9, respectively, with a half-width of 0.5 magnitude units. Shaded bands show 95% confidence intervals for the mean using 1,000 resamples of waveform records. The legend contains the number of earthquakes and waveform records, respectively.

## Tracking time dependent and final magnitude

The station-event records are used to design a multi-station deep-learning architecture for jointly estimating the time dependent and final magnitude. The model tests if seismic features provide rapid earthquake magnitude information as the seismic information evolves during rupture (see Materials and Methods). The model uses Fourier neural operators to encode the waveforms and combines the inputs with a graph neural network that connects the station location information with progressively longer waveforms describing the evolving earthquake source (Fig. 2). The input waveforms are aligned to the P-wave arrival time at each station. Every station contributes a time window of the same duration, $t$, starting at the P-wave arrival. A given $t$ does not correspond to a single instant of absolute time across the network since the P-wave travel time is removed with this temporal alignment and provided separately to the model for each station. Thus, the model tests when sufficient information is available to determine the magnitude and is not applicable to real-time applications. The model simultaneously outputs $M_w(t)$ and $M_w$, and is trained using the cumulative moment release in the STF and the published final magnitude as target variables.

The model incorporates four processing steps (Fig. 2). First, at each station a causal mask retains only the ground motion recorded up to the current observation time $t$ after the P-wave arrival at that station, which prevents including data from future waveform samples. Second, the Fourier neural operator encodes the waveform independently at each station by summing a spectral branch and a time-domain convolution branch. The spectral branch is limited to the lower Fourier coefficients that capture the smooth envelope of ground-motion growth. This acts as a low-pass filter for the abrupt amplitude changes at the P-wave arrival. The time-domain branch is acted on independently at each time step and any transients are fully captured in the amplitude trend and high-frequency details. Third, the graph neural network combines the encoded representations using a minimum of 3 and maximum of 16 stations per earthquake that are connected through message-passing edges. Fourth, gated-attention pooling aggregates the station representations into a single event-level encoding, which is passed through a multilayer perceptron to two task-specific prediction heads. The $M_w(t)$ prediction head passes information to the $M_w$ head and jointly output the model estimates.

The data for training is restricted to events that satisfy the multi-station model design. Earthquakes retained have a minimum of 3 stations with three components and complete instrument-response metadata. This reduces the number of available earthquakes from 991 to 382 with 10,877 station–event records from 4,946 stations. Events are split and all records from a given earthquake are assigned to a single group to prevent information leakage. The datasets contain 304 training, 39 validation, and 39 test earthquakes. We note the empirical STFs are only available for $5.7 \leq M_w \leq 9.0$ so the training dataset is augmented with 1,084 $3.0 \leq M \leq 5.5$ earthquakes with a source evolution represented by triangular moment-rate functions. Incorporating synthetic STFs for the lower magnitude events prevents model estimates from immediately regressing to the mean of an inverse log-linear distribution containing $M_w \geq 5.7$ earthquakes.

During model training, an input batch contains waveforms and the station configuration from 12 randomly selected earthquakes. The data augmentation produces unique batches with a particular emphasis on station geometry and signal duration. Waveform segments vary in total observation time $t$, sampled from durations between 0.5 to 40 seconds using 0.5-second increments, with a mask applied for the total 40 second duration. The stations are randomly sampled by using up to 16 from those available. This produces many different network geometries and station counts for the same earthquake. The training targets are the STF up to time $t$ that continues to evolve as more waveform information becomes available and the final magnitude. This model design allows us to test if multi-station waveform observations can accurately track the evolving magnitude and quantify the time required to constrain the final earthquake magnitude as rupture proceeds. Training is stable and the loss values show the model can recover the evolving earthquake size and final magnitude from continuous seismic waveforms. The validation and test data achieve mean absolute error of 0.248 and 0.222 magnitude units, respectively, for $M_{\mathrm{w}}(t)$ and 0.256 and 0.236 magnitude units, respectively, for the $M_{\mathrm{w}}$.

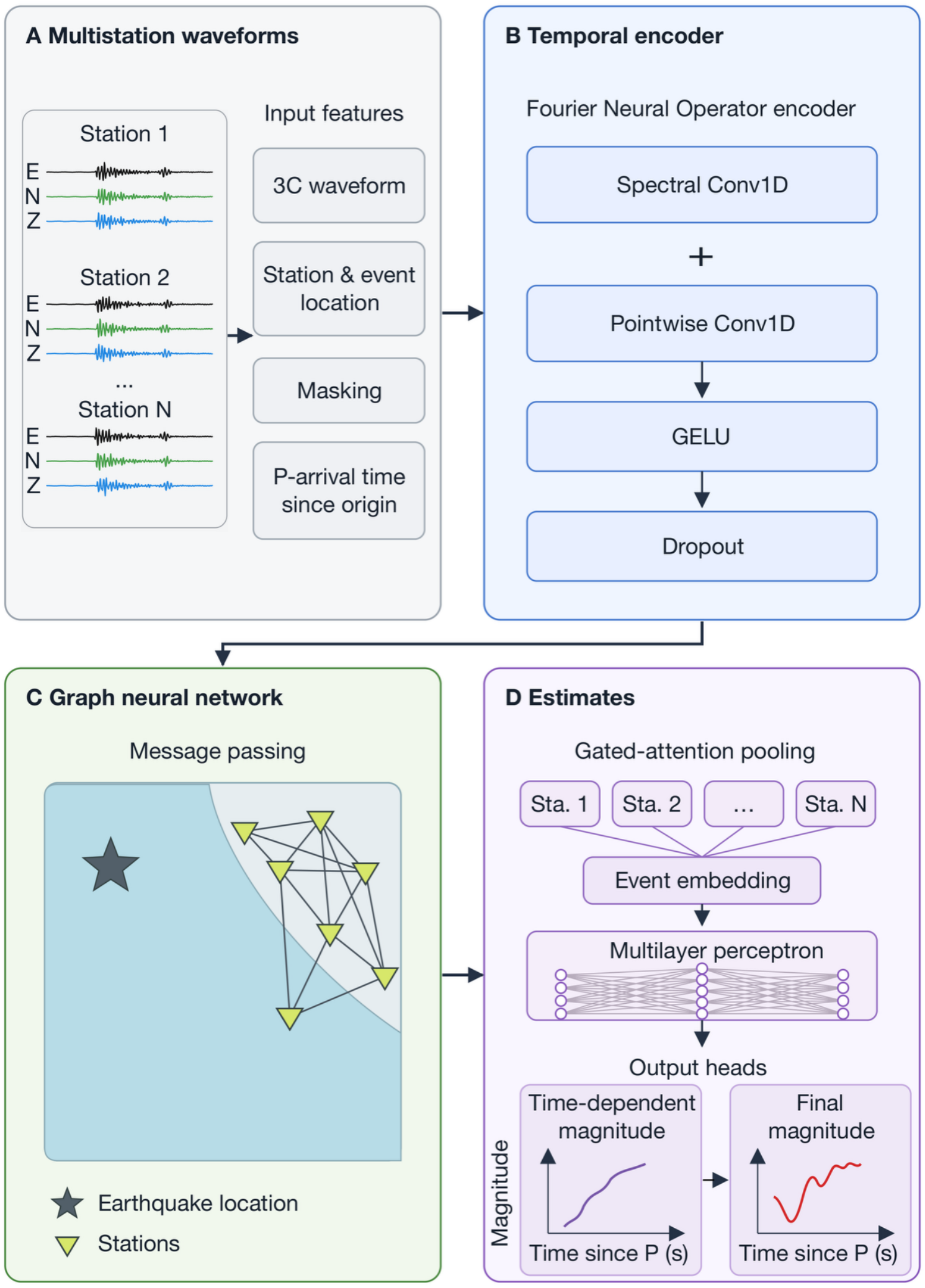

**Fig. 2. Multi-station joint estimation of time-dependent and final earthquake magnitude.** (**A**) Three-component waveforms from 3–16 seismic stations are combined with station and event locations. P-waves are aligned to the station arrival time. (**B**) A Fourier neural operator encodes each waveform by combining spectral and pointwise convolutions, Gaussian error linear unit (GELU) activation, and dropout. (**C**) A graph neural network applies message passing between stations. The star and triangles indicate the earthquake location and seismic stations, respectively, with black lines showing the message passing edges. (**D**) Gated-attention pooling aggregates the station representations into an embedding passed to a multilayer perceptron and then to two tasks heads with $M_{\mathrm{w}}$ informed by $M_{\mathrm{w}}(t)$. Both estimates are updated as the observation window increases.

Three examples with different sources and network configuration demonstrate the model is applicable for a range of magnitudes, tectonic settings, and station geometries (Fig. 3A). For visual clarity, five 40 second waveforms are shown per event, fewer than the number of stations the model uses (Fig. 3B). The first is an $M_w$ 6.1 event at 36 km depth on 10 June 2012 in the Dodecanese Islands, Greece. The magnitude is estimated from 8 broadband and 4 strong motion stations at distances between 30–191 km and a 121° azimuthal gap that reflects its offshore location. The event shows the model overestimates by 0.20 magnitude units at 2 seconds and quickly recovers. The second is an $M_w$ 7.1 event at 60 km depth on 7 April 2011 off the east coast of Honshu, Japan. The magnitude is estimated from 12 strong motion accelerometers at distances between 68–184 km with a 219° azimuthal gap. For this event, the final-magnitude estimate reaches the ±0.2 magnitude-unit threshold at 3.0 s after the P-wave arrival and subsequently remains close to the true magnitude throughout the 40-s observation window. The third is an $M_w$ 7.7 event at 27 km depth on 15 July 2009 off the west coast of South Island, New Zealand. The magnitude is estimated from 3 broadband and 5 strong motion stations at distances between 46–131 km with a 246° azimuthal gap. Remarkably, the final magnitude is well predicted, even though station PYZ, at 46 km distance, clips during the strongest shaking. The model first reaches the 0.2-magnitude-unit threshold at 14 seconds and has a mean residual of only −0.13 from 24 seconds onward.

The model reproduces the full moment-release history in all three cases, tracking each rupture from onset to final size and resolving both the steep early rise and the gradual flattening as moment release slows (Fig. 3C). Residuals remain small throughout, despite the wide azimuthal gaps in these station configurations. Seconds after the P-wave arrives, and long before slip is complete, the waveforms recorded across a network reveal not only what an earthquake has already become, but what it is going to be (Fig. 3D). The final-magnitude estimates all start near zero at $t = 0$, when only seismic noise is available prior to the P-wave arrival. The P-wave arrival produces an immediate increase in the first 0.1 second time interval and begins to converge. Notably, in all three events a stable model prediction precedes the peak of the moment rate. The Greece prediction is within 0.2 magnitude units of the known final size after 0.5 seconds and the peak moment rate is measured at 3.2 seconds. For the Japan event, the final magnitude prediction is at 3.0 seconds with a peak moment rate at 7.5 seconds. The New Zealand rupture, an order of magnitude larger in moment than the Japan event and more than two orders larger than the Greece quake, increases through the moderate magnitudes as its rupture grows and reaches a near-constant prediction at 13.7 seconds and a measured peak moment rate at 16.0 seconds. The model predicts final earthquake magnitude in approximately one-third of the time required for the rupture to release its total seismic moment.

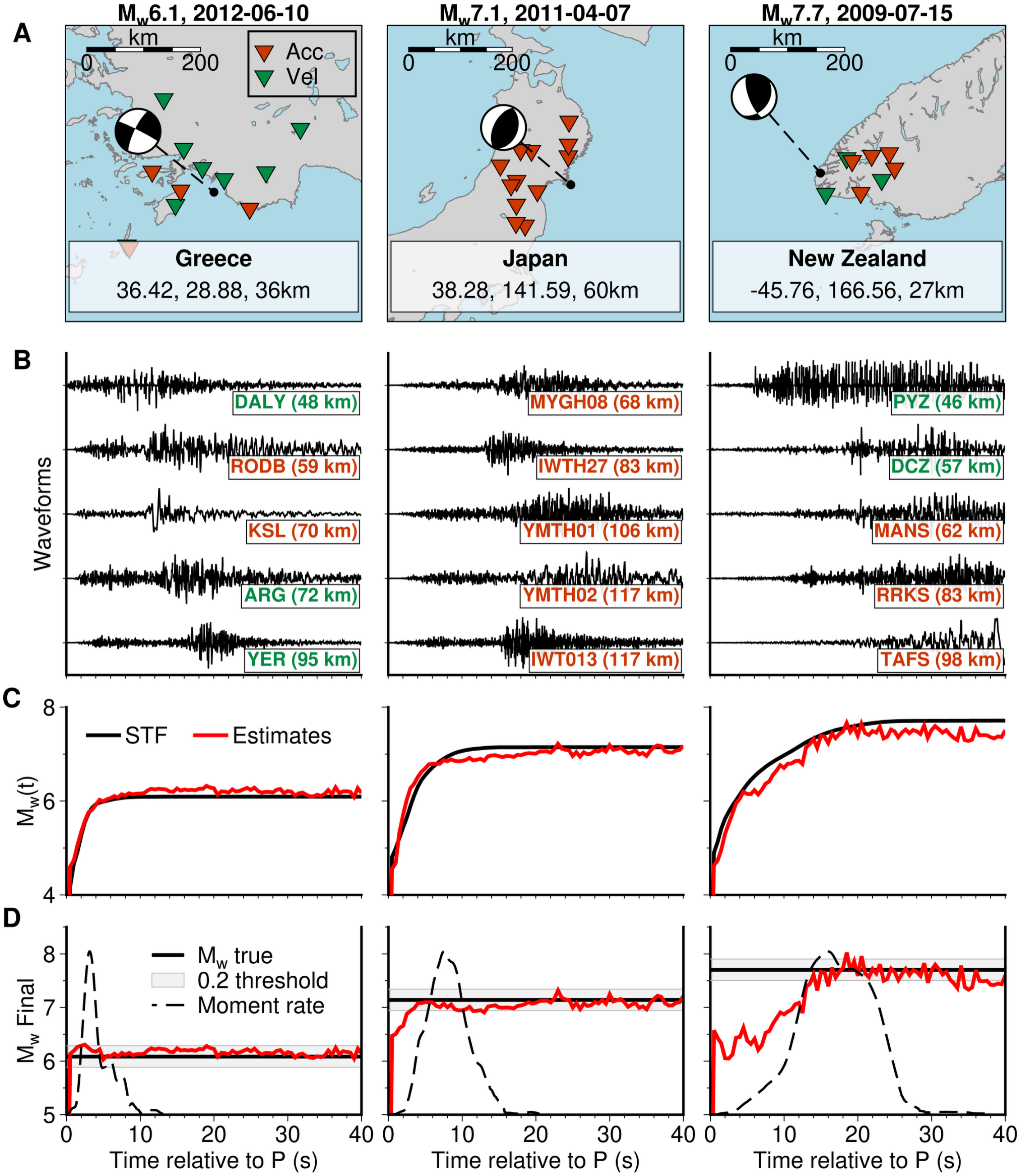

**Fig. 3. Time dependent and final magnitude estimates.** Three examples for Greece ($M_{\mathrm{w}}$ 6.1), Japan ($M_{\mathrm{w}}$ 7.1), and New Zealand ($M_{\mathrm{w}}$ 7.7). (**A**) Epicentral location (black dot), focal mechanisms, and red and green inverted triangles showing the stations for acceleration and velocity records, respectively. (**B**) Waveforms for five representative stations per event, aligned on their P-wave arrivals. Labels include station code and hypocentral distance with the color matching the instrument type. (**C**) Time-dependent magnitude derived from cumulative STF moment release (black) and model estimate (red). (**D**) Final-magnitude estimates (red) with the STF-derived final magnitude (black) and moment-rate (dashed). Gray bands indicate the ±0.2

magnitude-unit tolerance used to assess convergence. Time in (B)–(D) is measured relative to the P-wave arrival at each station.

## Final convergence time scales with earthquake size

The convergence time, $t_{\text{conv}}$, is determined when the predicted final magnitude remains within 0.20 magnitude units of the true value over the preceding 3-second window (see Materials and Methods), and compared with $T_{95}$, the time to release 95% of the moment in the empirical STF. We evaluate this relationship on the withheld global earthquakes together with an independent catalog of Chilean subduction-zone earthquakes (*27*) and a catalog of global $M_{\text{w}} \geq 6$ earthquakes that occurred in 2025–2026 after compiling the training and validation data set (table S1). The final magnitude becomes constrained on a timescale that grows systematically with earthquake size but remains substantially shorter than the time needed for near-complete moment release. Comparing $t_{\text{conv}}$ with $T_{95}$ shows that the final magnitude is constrained at approximately one-third of the time needed to release 95% of the moment (Fig. 4). Across the full magnitude range the ratio stays nearly constant and both increase in absolute terms with magnitude (inset Fig. 4). The time of maximum moment rate, $T_{\text{peak}}$, is investigated with $t_{\text{conv}}$ and consistently occurs before near-complete moment release, while the fitted $t_{\text{conv}}/T_{\text{peak}}$ trend stays below one across the evaluated magnitude range (fig. S2). Individual events scatter around it, and only a few sparsely sampled large events exceed it. From this model the final magnitude can typically be constrained before peak moment rate, not merely before moment release is nearly complete.

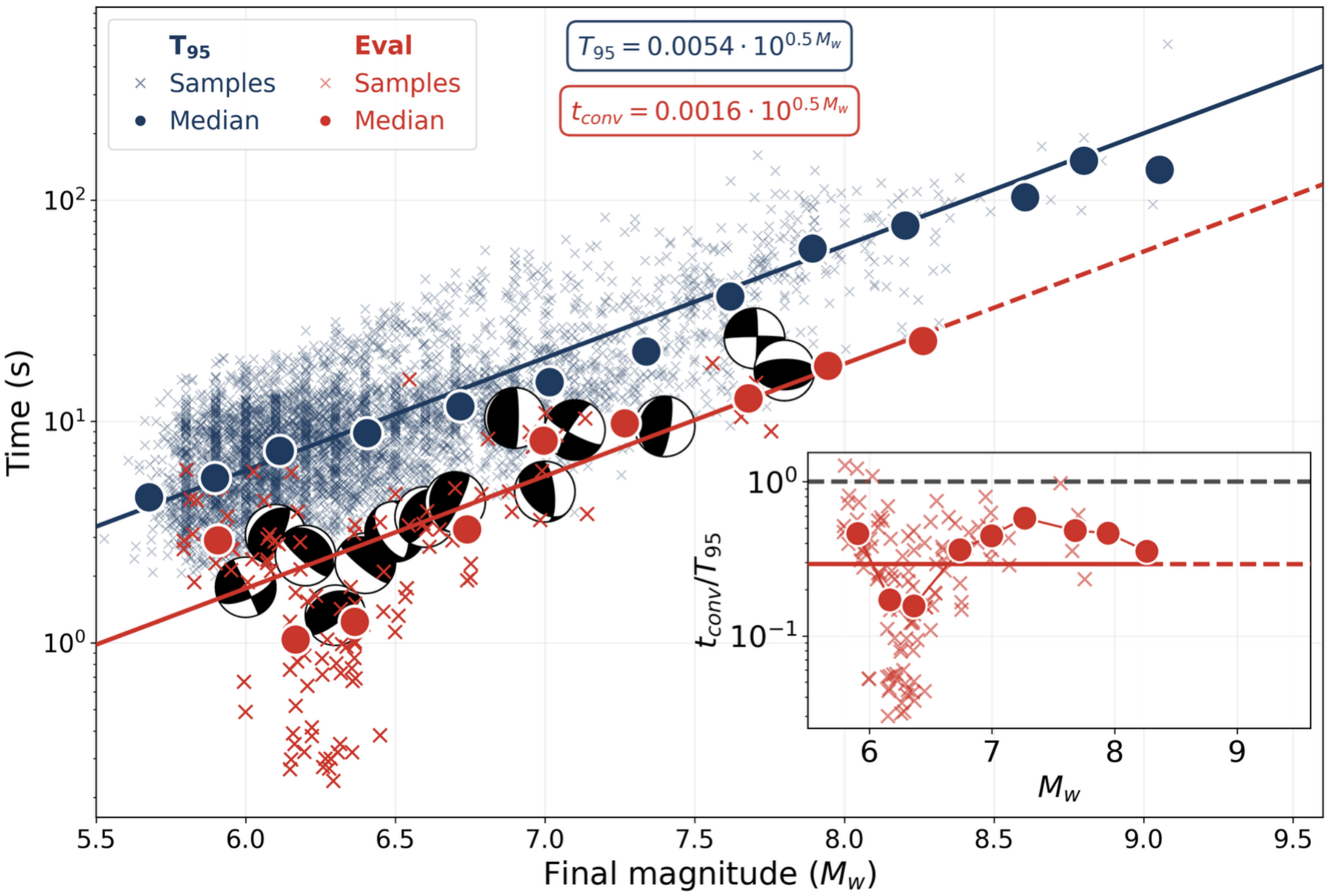

**Fig. 4. Final-magnitude convergence time with the rupture duration.** Time required to release 95% of the final seismic moment, $T_{95}$, computed from the empirical STF for 4,630 earthquakes in SCARDEC and U.S. Geological Survey catalogs (blue crosses). The median $T_{95}$ in each 0.2 magnitude bin (blue circles) with the curve fit relationship listed in top inset (blue

line). Convergence-time estimates, $t_{\mathrm{conv}}$, for the held-out test datasets (red crosses) with the median value (red circle) and curve fit listed in top inset (red line). Dashed segments extrapolate both relationships beyond the evaluated magnitude ranges. Focal-plane solutions for selected 2025–2026 earthquakes are shown at their corresponding $t_{\mathrm{conv}}$ and magnitude. Inset shows the ratio $t_{\mathrm{conv}}/T_{95}$ with individual events (crosses), binned medians (circles), and the fitted trend (line). The dashed line is unity.

The global dataset reveals scaling relationships of $T_{95} = 0.0054 \times 10^{0.5M_{\mathrm{w}}}$ s and $t_{\mathrm{conv}} = 0.0016 \times 10^{0.5M_{\mathrm{w}}}$ s. Thus, the final magnitude of an $M_{\mathrm{w}}$ 7 earthquake can be constrained within approximately 5 s of a 17-s rupture. Remarkably, the ratio $t_{\mathrm{conv}}/T_{95} \approx 1/3$ remains nearly independent of magnitude where larger earthquakes take longer to reveal their eventual size, but not a greater fraction of their rupture duration. This behavior is consistent with self-similar rupture scaling (*6, 11, 12*), $T \propto (M_0/\Delta\sigma)^{1/3}/v_{\mathrm{r}}$, where $M_0$ is seismic moment, $\Delta\sigma$ is stress drop, and $v_{\mathrm{r}}$ is rupture velocity. Despite substantial variability in rupture histories, the final magnitude becomes identifiable after approximately one-third of the time required to release 95% of the seismic moment. The persistence of this magnitude-invariant scaling across a global earthquake population points to a common organizing principle of rupture growth, through which the eventual earthquake size becomes discernible well before rupture completion. It is notable that the scaling appears to be independent of tectonic and geologic environment.

The rupture carries information about its ultimate size well before the final magnitude is realized dynamically. The continuous $M_{\mathrm{w}}(t)$ and $M_{\mathrm{w}}$ estimates provide an independent test of rupture predictability. Examining STFs suggests estimating the final magnitude is possible near peak moment release (“weak rupture predictability”) (*6*). Whereas analyzing slip-pulses show that the final magnitude may emerge within the first 5–10 seconds of large ruptures (“moderate predictability”) (*11*), although this may reflect methodological and event-selection biases (*14*). The waveform-based deep-learning model approach shown here avoids these limitations and goes beyond weak predictability; the estimate converges after approximately one-third of the seismic moment has been released, well before peak moment rate (fig. S2). However, because the convergence time scales with rupture duration (Fig. 4), it does not support the size-independent early emergence implied by moderate predictability.

The observed scaling $t_{\mathrm{conv}} \propto {M_0}^{1/3}$, together with the nearly magnitude-independent ratio $t_{\mathrm{conv}}/T_{95} \approx 1/3$, suggests a connection between the emergence of final magnitude information and the physical evolution of rupture. One possible interpretation is that the spatial extent of the fault’s pre-existing stressed state helps constrain eventual earthquake size. If faults approach failure at an approximately scale-independent characteristic strain-energy density, the stored elastic energy scales with the volume of the prestressed region, $E_{\mathrm{stored}} \sim u_{\mathrm{c}} L_{\mathrm{c}}^3$, where $u_{\mathrm{c}}$ is the characteristic strain-energy density and $L_{\mathrm{c}}$ is the region’s characteristic dimension. This is consistent with conventional constant-stress-drop scaling, $M_0 \propto \Delta\sigma L_{\mathrm{c}}^3$, but does not independently explain the observed convergence timescale. Rather, the early emergence of magnitude information raises the possibility that seismic waves progressively reveal the spatial scale of the prestressed region before rupture completion. The emergence of magnitude information may reflect the progressive sampling of a pre-existing stress and energy landscape as rupture expands (Supplementary Text).

Under this hypothesis, the pre-rupture energy landscape may constrain the scale available to the rupture without uniquely determining its final magnitude at nucleation. As rupture propagates, the evolving seismic wavefield increasingly reflects the spatial extent and dynamics of the developing rupture. Earthquake magnitude is therefore not fully observable at rupture onset nor necessarily withheld until rupture ends. The convergence timescale provides an empirical measure of when final magnitude becomes reliably identifiable from the evolving seismic wavefield. The scaling relationship developed here identifies this fundamental time scale for deriving the magnitude directly from continuous seismic waveforms and shows magnitude-dependent timescale that is consistent with self-similar rupture growth.

**Acknowledgments:** This material is based upon work supported by the U.S. Department of Energy, Office of Science, Office of Basic Energy Sciences, Geosciences program under Award Number LANLE3CB. We thank Jean-Paul Ampuero and Quentin Bletery for inspiring discussions. Los Alamos National Laboratory is operated by Triad National Security, LLC, for the National Nuclear Security Administration of U.S. Department of Energy (Contract No. 89233218CNA000001). This work is approved for unlimited release LA-UR-26-29408.

**Funding:** U.S. Department of Energy, Office of Science, Office of Basic Energy Sciences, Geosciences program under Award Number LANLE3CB (CWJ).

**Author contributions:**

Conceptualization: PL, PAJ, CWJ

Data curation: PL

Formal analysis: PL, PAJ, CWJ

Funding acquisition: CWJ

Investigation: PL

Methodology: PL, CWJ

Software: PL

Supervision: CWJ

Writing – original draft: PL, PAJ, CWJ

Writing – review & editing: PL, PAJ, CWJ

**Competing interests:** There are no competing interests to declare.

**Data, code, and materials availability:** The data, trained model weights, training and inference code, and a Jupyter notebook demonstrating magnitude estimation are available at Zenodo (https://doi.org/10.5281/zenodo.24910022).

## Supplementary Materials

Materials and Methods

Supplementary Text

Figs. S1 and S2

Table S1

References (*28-35*)

# Supplementary Materials for

## How quickly can we know the final magnitude for large earthquakes?

Pablo Lara, Paul A. Johnson, Christopher W. Johnson

Corresponding author: plara@lanl.gov

**The PDF file includes:**

Materials and Methods
Supplementary Text
Figs. S1 and S2
Table S1
References (*28–35*)

# Materials and Methods

## Waveform acquisition and source time function association

A global catalog of large magnitude ($M \geq 5.7$) earthquake STFs is developed by combining two complementary global databases from the U.S. Geological Survey Finite Fault catalog (*23, 24*) and the SCARDEC catalog (*22*). The SCARDEC catalog is the primary source for the STFs and is supplemented with U.S. Geological Survey finite-fault solutions for any events not in the SCARDEC catalog. Corresponding three component seismic waveforms are obtained from the EarthScope federated repositories using the ObsPyDMT API (*25*). This includes broadband velocity and strong-motion acceleration waveforms. Earthquake waveforms for events in Japan are incorporated using strong-motion acceleration waveforms from the K-NET and KiK-net networks (*26*).

The initial waveform compilation contains 35,209 three component waveform records from 1,255 earthquakes. Not all events with STFs have waveform data available in public archives. Many earthquakes occur in regions with sparse station coverage installed when global seismic networks were less developed, or within oceanic locations far from land-based seismometers. Quality control is performed to retain only seismograms with reliable earthquake signals and well-constrained P-wave arrivals. Phase arrivals are obtained using PhaseNet (*28*) to estimate the P-wave detection probability for each waveform. Records without a valid P-wave detection above 0.3 threshold are discarded. The procedure removes 372 seismograms that contain substantial data gaps, instrumental artifacts, or insufficient signal-to-noise levels that prevent reliable phase identification. Candidate phase picks are further evaluated using the P-wave picking model of the E3WS framework (*29*) to remove false positives that are detected in the phase arrival catalog. An absolute difference less than 3 seconds is required between the E3WS and theoretical P-wave arrival time, which removes 918 seismograms.

The STF and waveform station–event pairs are restricted to a maximum of 200 km epicentral distance. If multiple recordings are available for the same station–event pair, only one is retained to avoid duplicates. If both strong-motion acceleration and broadband velocity recordings are available, the acceleration record is prioritized because it is less likely to clip during large nearby earthquakes. After quality control and association with the available STFs, the resulting database contains 12,048 unique station–event records from 991 earthquakes spanning 1993 to 2025.

## Data preprocessing

The time-dependent magnitude, $M_{\mathrm{w}}(t)$, is derived from each STF and used as the training target for the corresponding waveforms. Here, $t$, is relative to the elapsed time after the station P-wave arrival. The STF describes the seismic moment-release rate, $\dot{M}_0(t)$, in units of $\mathrm{N\,m\,s^{-1}}$, and is integrated using the trapezoidal rule to obtain the cumulative seismic moment expressed in $\mathrm{N\,m}$ and converted it to moment magnitude using the Hanks–Kanamori relation (*30*).

$$M_{\mathrm{w}}(t) = \frac{2}{3}\left[\log_{10} M_0(t) - 9.1\right], \tag{S1}$$

Since the moment magnitude is logarithmic and undefined when the cumulative seismic moment is zero, $M_{\mathrm{w}}(t)$ is computed only after the onset of positive moment release. Once the moment rate returns to zero and the cumulative seismic moment no longer increases, $M_{\mathrm{w}}(t)$ is held constant at the final value. The resulting time series represents the growth of the earthquake where $M_{\mathrm{w}}(t)$ increases as seismic moment accumulates and approaches the final moment magnitude when the cumulative seismic moment stabilizes. The $M_{\mathrm{w}}(t)$ time series is interpolated to uniform 0.5 second intervals spanning 0.5 to 40 seconds that is consistent with the temporal sampling used to construct the model inputs and training targets.

The corresponding waveforms for the STF are retained only if all three components (E, N, Z) and complete instrument-response metadata is available. The seismograms are converted into acceleration time series in $\mathrm{m\,s^{-2}}$ without considering differences in sampling rate, channel orientation, sensor type, and data provenance. The global broadband and strong-motion data retrieved from EarthScope is preprocessed by removing the mean, detrending, and applying a 5% cosine taper before deconvolving the frequency-dependent instrument response to acceleration. The K-NET and KiK-net strong-motion records are corrected using the calibration factor provided in the native file header during waveform reading to convert the recorded values directly to acceleration. A 0.1–24 Hz bandpass filter is applied to remove long-period drift and high-frequency instrumental noise. All waveforms are resampled to a standardized 50 Hz, corresponding to a Nyquist frequency of 25 Hz. Records without standard horizontal orientations, such as 1–2–Z, are rotated to the East–North–Vertical coordinate system using the channel azimuth and dip metadata. Each recording is trimmed to a 44 second window, comprising 4 seconds before and 40 seconds after the P-wave arrival. These criteria reduce the database from 991 earthquakes to 382 earthquakes with 10,877 station–event records from 4,946 unique seismic stations. The final dataset comprises earthquakes of $M_\mathrm{w}\,5.7–9.0$ that occurred between 1996 and 2025 at depths of 4–108 km.

## Dataset partitioning

All observations associated with the same earthquake are assigned to a single subset, thereby preventing information leakage across the training, validation, and test sets. Earthquakes are grouped into 0.1-magnitude bins and distributed to preserve comparable magnitude and mean epicentral-distance distributions across these sets. For the more densely populated lower-magnitude bins, an approximately 80/10/10 split is used for the training, validation, and test sets, respectively. For the larger magnitudes, the partitioning is adjusted to include at least one event in the validation and test sets when possible because there are less earthquakes with both a STF and sufficient waveform coverage available following the quality control. These assignments are further refined to reduce large differences in the number of available stations per event among the three sets within each magnitude bin. The only magnitude-9 event and the longest-duration rupture in the dataset is the 2011 $M_\mathrm{w}\,9.0$ Tohoku earthquake. This data is assigned to the training set to expose the model to the upper limits of the magnitude considered in this study. Therefore, the test data has a maximum magnitude of $M_\mathrm{w}\,8.3$ that demonstrate the upper limits of the model performance. The data partitioning results in 304 training, 39 validation, and 39 test events.

The empirical STF catalog includes 304 training earthquakes of $M_\mathrm{w} \geq 5.7$, and the resulting training set has a mean magnitude of $M_\mathrm{w}\,6.35$ and a median magnitude of $M_\mathrm{w}\,6.28$. When short observation windows provide limited information, final-magnitude estimates can regress toward the center of this training distribution. This tendency can produce apparent early accuracy for earthquakes near $M_\mathrm{w}\,6.3$, before the final magnitudes are constrained by the waveforms. To reduce the influence of the training distribution on these early estimates, we augment the training set using 5,838 observed seismograms from the E3WS dataset (*29*), comprising 1,084 earthquakes spanning $M3.0–5.5$. After augmentation, the training set contains 1,388 earthquakes, and its mean and median magnitudes decrease to $M_\mathrm{w}\,4.43$ and $M_\mathrm{w}\,4.10$, respectively. The E3WS dataset waveforms undergo the same preprocessing as the large-earthquake records. The augmented events are stratified by magnitude in bins of 0.1 units and allocated to the training, validation, and test sets in proportions of 70%, 15%, and 15%, respectively.

Empirical STFs are unavailable for these small-magnitude earthquakes. The primary assumption with including these events in the catalog magnitude correctly scales to moment magnitude. We represent their source evolution using triangular moment-rate functions. Following the cube-root moment scaling, $T \propto M_0^{1/3}$ *(31)*, we prescribe the STF duration as

$$T = 10^{0.5(M-5)}, \tag{S2}$$

where $T$ is the source duration in seconds and $M$ is the catalog magnitude. Each STF increases linearly from zero at rupture onset to its maximum at $T/2$ and then decreases linearly to zero at $T$. The resulting triangular STF is numerically normalized so that its time integral equals the seismic moment corresponding to the catalog magnitude. The synthetic time-dependent magnitude targets are obtained by integrating these STFs and applying the moment-to-magnitude conversion described above. The resulting targets are paired with the corresponding observed waveforms from the E3WS dataset.

## Model input

For station $i$, let $P_i$ denote the P-wave arrival time in seconds. At observation duration $t$, the available waveform extends from $P_i - 4$ to $P_i + t$, providing a fixed 4-second pre-P-wave interval and the first $t$ seconds of ground motion following the P-wave arrival. The observation duration ranges from 0.5 to 40 seconds in 0.5-second increments, and the magnitude targets are discretized onto this same temporal resolution. At each time sample the target is obtained by linear interpolation of the cumulative STF onto $t$, which provides the magnitude released at that instant even where the underlying STF is sampled irregularly. At $t = 0$, the input contains only the fixed 4-second pre-P-wave noise interval, and both time dependent and final magnitude targets are set to zero. Each station waveform is represented on a fixed 44-second time series sampled at 50 Hz, extending from $P_i - 4$ to $P_i + 40$, that contains 2,200 discrete waveform samples. Waveform samples occurring after $P_i + t$ are set to zero using a causal mask that retains the total length of 44 seconds, thus preventing the model from accessing future waveform information.

The waveform, geometric, and temporal features are concatenated into a 4-dimensional batched tensor with dimensions $[B, N_{\text{sta}}, C, L]$. The batch size $B$ is set to 12 for training. The number of stations, $N_{\text{sta}}$, is set to the largest value represented by any sample in the mini-batch that ranges from 3 to 16. Samples with fewer than $N_{\text{sta}}$ active stations are zero-padded along the station dimension and a mask is applied to distinguish active stations from padded dimensions. The input channels, $C$, is 93 features and comprised of 3 waveforms, 84 geometric properties, and 6 temporal channels. The waveforms are the 3 sensor components. The geometric properties encode the station location, event location, and source-to-station displacement vector in Earth-Centered, Earth-Fixed coordinates. The geocentric positional embedding abstracts the coordinates so the model can learn global representations. The geometric properties encode three spatial vectors per station–event pair, the station location, the event location, and the displacement vector between them, each in Earth-Centered, Earth-Fixed Cartesian coordinates. Station and event locations are normalized by Earth radius (6371 km), whereas the displacement vector and hypocentral distance are normalized by 200 km. Station elevation and event depth are normalized by 10 km and 100 km, respectively. Each coordinate is therefore also passed through a Fourier positional embedding, which re-expresses it as the sine and cosine of the coordinate multiplied by 4 logarithmically spaced frequencies of 1.0, 2.154, 4.642, and 10.0, exposing spatial variation at multiple scales simultaneously. This yields $3 \times 4 \times 2 = 24$ embedded values per vector, which combined with the 3 unmodified raw coordinates gives 27 channels per vector, and $3 \times 27 = 81$ channels across the three vectors. The six temporal features comprise the causal mask, time relative to the station-specific P-wave arrival, observation duration $t$, P-wave arrival time relative to the earthquake origin, origin-relative time of each waveform sample, and the last observed origin-relative time. The final dimension is $L$, set to 2,200 for the temporal length.

Two distinct temporal resolutions operate on this tensor. The waveforms themselves remain at the 50 Hz sampling of the underlying records, giving the 2,200 samples of $L$, whereas the observation duration and the magnitude targets are discretized to a coarser 0.5-second resolution spanning 0.5 to 40 seconds. A binary causal mask is then applied along $L$, zeroing every sample recorded after $P_i + t$ at each station. Advancing $t$ across the 0.5-second grid therefore reveals successively longer portions of the same fixed-length input, and the model is trained at every step to estimate the magnitude released so far and the magnitude the rupture will eventually reach.

## Graph Neural Network Deep Learning Model

We develop a multi-station deep-learning model that combines a Fourier Neural Operator (FNO) for temporal waveform encoding with a graph neural network for information exchange among stations (*32, 33*). The model processes three component waveforms from multiple stations recording the same earthquake and estimates the instantaneous and final magnitudes at observation durations from $t = 0$ to 40 seconds after the P-wave arrival. For each earthquake and observation duration, the model uses between 3 and 16 stations.

The FNO encoder processes each station independently. An initial projection maps the 93 input channels to 144 latent channels, followed by four spectral-convolution blocks operating jointly in the frequency and time domains. In each block, a spectral convolution applies learnable complex-valued weights to the first 72 Fourier modes, while a pointwise convolution operates on the temporal representation. Their outputs are combined and passed through instance normalization and 20% dropout, with Gaussian Error Linear Unit (GELU) activation applied in the first three blocks. After the fourth block, the representation at the last observed time step is extracted as a 144-dimensional station embedding summarizing the waveform information available up to observation duration $t$.

The station embeddings form the graph nodes. Five message-passing blocks update each node using the source- and target-node embeddings and fully connected edge attributes comprising the three-dimensional interstation displacement vector and scalar distance. A two-layer multilayer perceptron with a 288-unit hidden layer, GELU activation, and 15% dropout maps these features to 144-dimensional messages. Messages received by each station are mean-aggregated and incorporated through a second multilayer perceptron with the same architecture. Each block includes a residual connection and layer normalization, and the station mask prevents padded or dropped stations from participating in message passing.

The updated station embeddings are combined into an event-level representation through gated attention pooling. A two-layer multilayer perceptron with a 192-unit hidden layer computes an attention logit for each active station, and softmax normalization converts the logits into station weights. Their weighted sum yields a 144-dimensional event representation, which is concatenated with the observation duration $t$. The resulting 145-dimensional feature vector is transformed by a three-layer multilayer perceptron with 384 hidden units per layer, GELU activations, and 15% dropout into a 384-dimensional latent representation, $\mathbf{z}$, of the observed earthquake state.

The instantaneous-magnitude head maps $\mathbf{z}$ to an estimate of $M_{\text{inst}}(t)$ through a two-layer multilayer perceptron with a 256-unit hidden layer, GELU activation, and 15% dropout. The final-magnitude head concatenates $\mathbf{z}$ with the estimated instantaneous magnitude and applies an multilayer perceptron with the same architecture to estimate the final magnitude. The instantaneous-magnitude estimation is detached before this concatenation, preventing gradients from the final-magnitude loss from propagating into the instantaneous-magnitude head.

## Model training and data augmentation

The model is trained using AdamW optimizer (*34*), with a learning rate of $10^{-4}$, a weight decay of $10^{-4}$, and a batch size of 12 distributed across 8 GPUs for an effective batch size of 96. When more than 16 stations are available, a random subset of 16 is selected independently for each earthquake–observation-time sample. Station dropout is subsequently applied at a rate of 20%, while retaining at least three active stations, to improve robustness to variations in station availability.

The observation time $t$ for each sample takes values on a fixed interval of 0.5-second spanning 0.5 to 40 seconds after the P-wave arrival. The model is trained to predict both the time dependent magnitude up to $t$ and the final magnitude at every time interval. A station subset is sampled independently for each earthquake and observation-time pair and the order of these pairs is shuffled every epoch. An additional pre-arrival sample at $t = 0$ that containing only noise is included with both targets set to zero and allows the model to learn the absence of signal.

Huber losses with $\delta = 0.2$ are applied to the instantaneous- and final-magnitude predictions and combined with equal weights. To account for the imbalance toward smaller earthquakes, samples with final magnitude $M > 6.7$ are assigned a linearly increasing weight, $w(M) = 1 + 0.3(M - 6.7)$, where $M = 6.7$ is the reference magnitude above which loss weighting is applied. The coefficient $0.3$ provides a moderate increase in the contribution of larger earthquakes without allowing them to dominate the training loss.

The learning rate is halved after five epochs without improvement in the combined validation MAE, down to a minimum of $10^{-6}$. Gradient norms are clipped at 1.0. Training is terminated after 20 epochs without an improvement of at least $5 \times 10^{-4}$ in the combined validation MAE, with a maximum of 150 epochs. The checkpoint with the lowest combined validation MAE is retained for testing.

## Independent Inference Data Set

The trained model is evaluated using 0.1 second intervals for the 0–40 second duration. For each subset of 3 to 16 stations, the time dependent and final magnitude at each observation duration is estimated as the average over multiple station subsets of that size rather than a single observation. All possible subsets are used when 10 or fewer exist, otherwise 10 subsets are randomly selected. Averaging over station subsets, combined with the data-partitioning scheme described above, ensures that the reported model validation and test metrics reflect the expected behavior under its native station-sampling procedure rather than any single, possibly favorable, station combination.

To assess generalization beyond the training/validation/testing domain, the final model without retraining or fine-tuning is applied to two independent data sets: a catalog of Chilean subduction-zone earthquakes containing a strong-motion waveform database and STFs (*27*), and a catalog of global $M_{\text{w}} \geq 6$ earthquakes that occurred in 2025–2026. Neither data set contributes to the training, validation, or testing data set. The Chilean subset provides an out-of-distribution test of the ability of the model to generalize to a seismotectonic region and station network not observed during training.

For a subset of the Chilean events, the catalog origin time is inconsistent across stations recording the same earthquake, whereas the P-wave picks themselves are assumed reliable. To avoid propagating this origin-time error into the input window, the reported origin time was discarded for these events. A per-station reference time was instead derived from the P-wave pick at each station minus the theoretical P-wave travel time, computed from the event depth and station epicentral distance using a 1-D regional velocity model (*35*).

The 2025–2026 subset provides an additional out-of-distribution test of temporal generalization, comprising 85 events independent of the training, validation, and test sets. Waveforms for the 2025–2026 earthquakes were downloaded and preprocessed using the same procedures described above. For events with fewer than three qualifying stations, the nearest station record was duplicated to reach the minimum of three station inputs. These replicated inputs do not provide independent station observations or additional source–station geometries.

For each event in the validation, test, Chilean, and 2025–2026 datasets, the final-magnitude convergence time is defined as the earliest observation duration after which the average estimate remains within 0.20 magnitude units of the true final magnitude over a 3-second stability window, allowing up to 20% of the points within that window to exceed the threshold. The threshold-based criterion provides an initial semi-automated convergence-time estimate for every event, which is then manually inspected against the predicted magnitude curve. For most events, the automatic criterion performs well. In a small number of cases, the criterion flags an implausibly early or late convergence time because of irregular prediction behavior associated with signal clipping, poor station geometry, or limited azimuthal coverage, rather than a genuine change in the predicted magnitude.

## Supplementary Text

### Universality

The convergence time, defined as the time after P-wave arrival at which the magnitude estimate settles at its final value, follows

$$t_{\mathrm{conv}} = 0.0016 \times 10^{0.5M} \text{ s.} \tag{S3}$$

Using the Hanks–Kanamori relation

$$M_0 = 10^{1.5M+9.1} \text{ N m,} \tag{S4}$$

this is equivalent to

$$t_{\mathrm{conv}} \approx 1.5 \times 10^{-6} \, M_0^{1/3}, \qquad M_0 \approx 3.1 \times 10^{17} \, t_{\mathrm{conv}}^{3}, \tag{S5}$$

with $t_{\mathrm{conv}}$ in seconds and $M_0$ in N m. The exponent of $1/3$ is consistent with that governing rupture duration,

$$T \propto \frac{(M_0/\Delta\sigma)^{1/3}}{v_{\mathrm{r}}}, \tag{S6}$$

under the assumption of approximately constant stress drop and rupture velocity. Consequently, the ratio $t_{\mathrm{conv}}/T$ is expected to be approximately independent of magnitude. For an $M$ 7 event, $t_{\mathrm{conv}} \approx 5.1$ s, compared with a rupture duration of roughly 17 s, giving a ratio of approximately $1/3$. This magnitude-independent ratio is consistent with self-similar rupture scaling, commonly associated with approximately constant stress drop $\Delta\sigma$ and rupture velocity $v_{\mathrm{r}}$.

Our results therefore do not indicate that the model detects a size-independent precursory signal. Instead, the convergence time scales with the overall rupture duration, suggesting that the final magnitude is constrained after a roughly fixed fraction of the characteristic rupture timescale. Because $t_{\mathrm{conv}}$ represents only a fraction of the rupture duration, the estimate can converge before near-complete moment release. For crack-like early growth ($\dot{M}_0 \propto t^2$), approximately 4% of the final moment would have been released by $t_{\mathrm{conv}}$, assuming $t_{\mathrm{conv}}$ is measured from rupture initiation. For a triangular moment-rate function peaking at $T/3$, the corresponding fraction is approximately 33%. These examples illustrate that the waveforms can constrain the eventual earthquake size well before near-complete moment release, consistent with the model resolving the final magnitude while the rupture is still developing.

Under the same self-similar assumptions, the available elastic energy associated with the stress drop scales linearly with seismic moment,

$$\Delta W \approx \frac{\Delta\sigma}{2\mu} M_0, \tag{S7}$$

where $\mu$ is the rigidity. Because $M_0 \propto t_{\mathrm{conv}}^3$, the convergence time also sets the energy scale of the event,

$$\Delta W \propto t_{\mathrm{conv}}^3. \tag{S8}$$

Using $\Delta\sigma \approx 3$ MPa and $\mu \approx 30$ GPa gives

$$\log_{10} \Delta W \approx 1.5M + 4.8 \tag{S9}$$

(in joules), consistent with the Gutenberg–Richter radiated-energy scaling if radiation efficiency is high.

Several caveats apply. First, a fixed-fraction convergence time follows from self-similarity alone, so our data are consistent with, but do not demonstrate, a universal energy density. Second, the absolute value of $\Delta W$ requires an independent estimate of stress drop or radiation efficiency, which $t_{\mathrm{conv}}$ does not provide. Finally, $t_{\mathrm{conv}}$ still grows as $M_0^{1/3}$, so larger events take proportionally longer to reveal their size, and the constraint is conditional on elapsed time rather than a deterministic early signature.

## Strain-energy scaling and the emergence of earthquake magnitude

We examine whether the observed convergence scaling is consistent with a characteristic elastic energy density in the fault region that ultimately ruptures. Let $L_{\mathrm{c}}$ denote a characteristic rupture dimension and $\sigma_{\mathrm{c}}$ the characteristic pre-rupture shear stress. The elastic strain energy associated with this region scales as

$$E_{\mathrm{stored}} \sim C \frac{\sigma_{\mathrm{c}}^2}{2\mu} L_{\mathrm{c}}^3, \tag{S10}$$

where $\mu$ is shear modulus and $C$ is a dimensionless geometric factor accounting for source geometry and the spatial distribution of stress.

For approximately self-similar ruptures, seismic moment scales as

$$M_0 \sim \Delta\sigma L_{\mathrm{c}}^3, \tag{S11}$$

where $\Delta\sigma$ is stress drop and geometric factors are absorbed into $C$. Combining these relationships gives

$$E_{\mathrm{stored}} \sim C \frac{\sigma_{\mathrm{c}}^2}{2\mu\Delta\sigma} M_0. \tag{S12}$$

Writing $\sigma_{\mathrm{c}} = \mu\epsilon_{\mathrm{c}}$ and $\Delta\sigma = k_{\Delta}\mu\epsilon_{\mathrm{c}}$, where $\epsilon_{\mathrm{c}}$ is the characteristic stored shear strain and $k_{\Delta}$ is the dimensionless ratio of stress drop to stored stress, we obtain

$$E_{\mathrm{stored}} \sim \frac{C}{2k_{\Delta}} \epsilon_{\mathrm{c}} M_0. \tag{S13}$$

Thus, if $\epsilon_{\mathrm{c}}$, $k_{\Delta}$, and $C$ do not vary systematically with magnitude, the stored elastic energy scales linearly with seismic moment. Equivalently, the characteristic strain-energy density,

$$u_{\mathrm{c}} = \frac{\sigma_{\mathrm{c}}^2}{2\mu} = \frac{1}{2} \mu \epsilon_{\mathrm{c}}^2, \tag{S14}$$

is magnitude-independent if $\mu$ and $\epsilon_{\mathrm{c}}$ are approximately magnitude-independent.

The observed convergence relationship, $t_{\mathrm{conv}} \propto M_0^{1/3}$, and the independently determined moment-release scaling, $T_{95} \propto M_0^{1/3}$, imply that $t_{\mathrm{conv}}/T_{95}$ is approximately magnitude-independent. This result is consistent with self-similar rupture growth, for which characteristic rupture duration scales as

$$T \propto \frac{1}{v_{\mathrm{r}}} \left( \frac{M_0}{\Delta\sigma} \right)^{1/3}, \tag{S15}$$

where $v_{\mathrm{r}}$ is an effective rupture velocity. For approximately magnitude-independent stress drop and rupture velocity, both rupture duration and convergence time exhibit the observed $M_0^{1/3}$ dependence. This agreement does not require a scale-invariant critical strain-energy density and therefore cannot independently establish one.

Nevertheless, the observed emergence of final magnitude information before rupture completion suggests a possible connection to the fault’s pre-existing mechanical state. If a characteristic strain-energy density exists in regions approaching failure, the total stored energy would depend primarily on the spatial extent of those regions. Early rupture evolution could then contain information about their characteristic dimensions, allowing seismic waveforms to constrain eventual magnitude before the rupture has traversed the entire fault. This interpretation is consistent with the observed scaling but remains a hypothesis rather than a unique consequence of self-similar rupture growth.

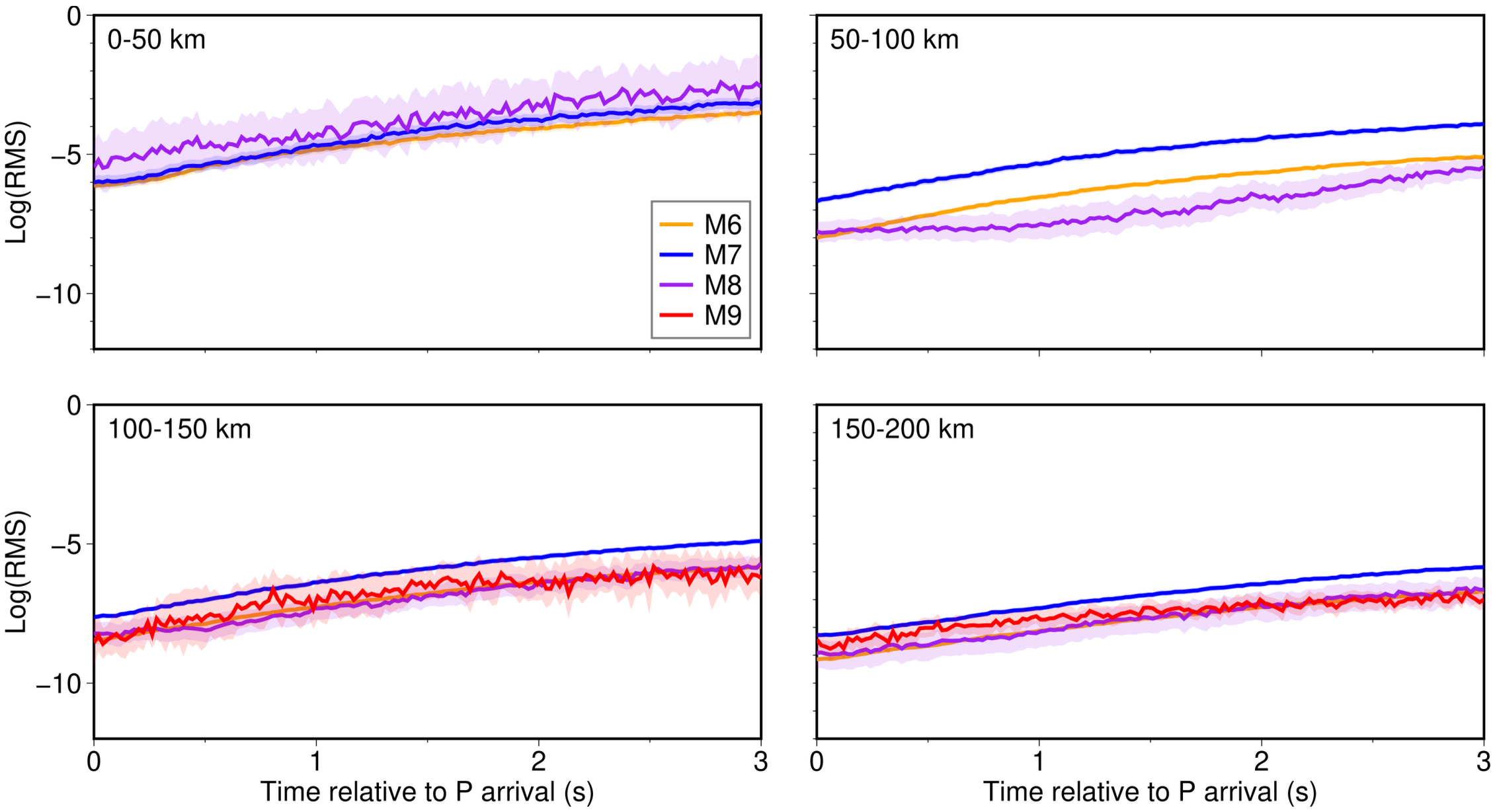

**Fig. S1.**

**Early amplitude evolution during the first 3 seconds after the P-wave arrival.** Same as Fig. 1B, but restricted to the first 3 seconds after the P-wave arrival. At each time sample the amplitude is computed as $\mathrm{RMS}_{3C}(t) = \sqrt{(E(t)^2 + N(t)^2 + Z(t)^2)/3}$, where $E$, $N$, and $Z$ are the three waveform components. Orange, blue, purple, and red curves represent magnitude groups centered on $M_w$ 6, 7, 8, and 9, respectively, with a half-width of 0.5 magnitude units. Shaded bands show 95% confidence intervals for the mean using 1,000 resamples of waveform records.

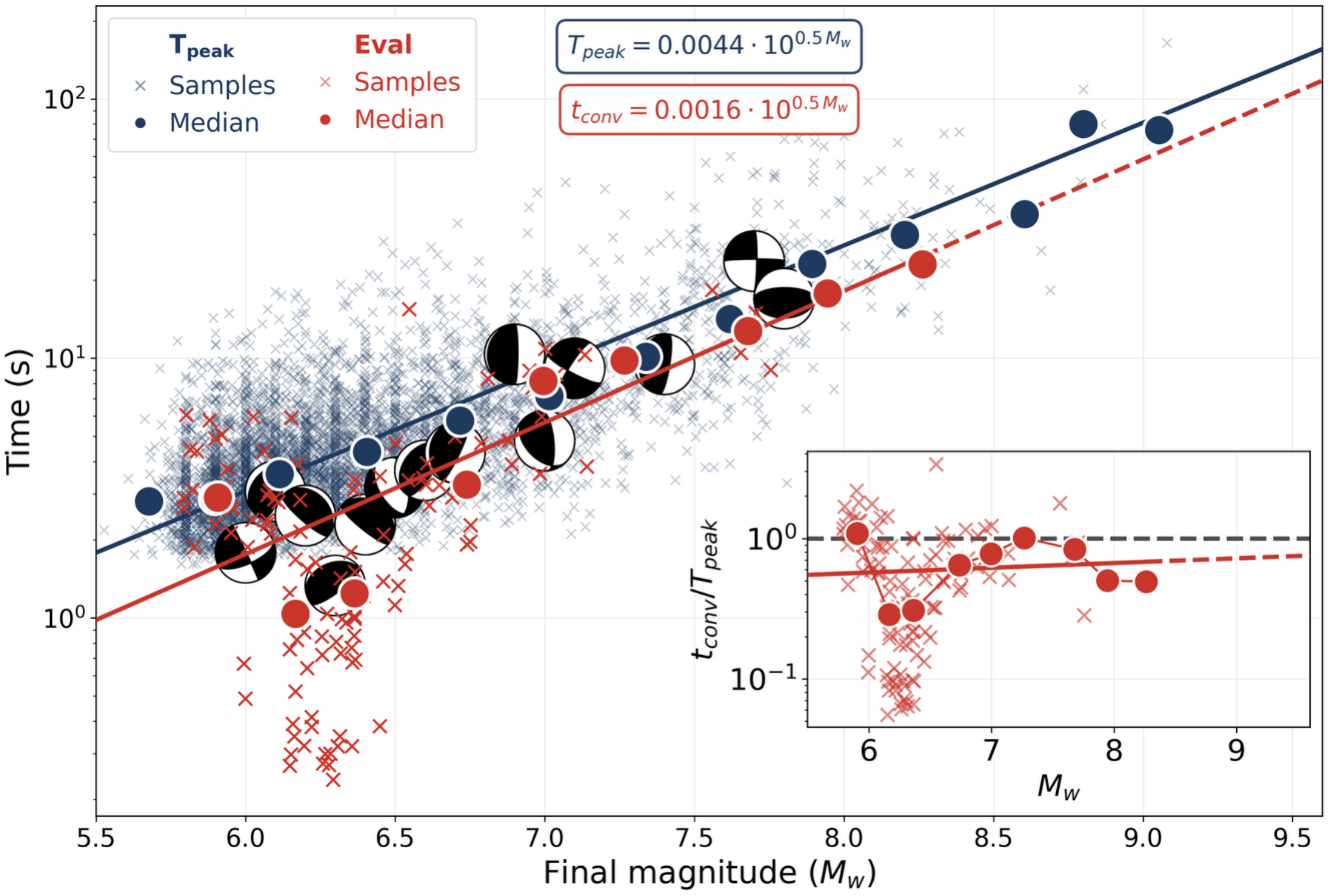

**Fig. S2.**

**Final-magnitude convergence time compared with the time of peak moment release.** Same as Fig. 4, but with $T_{\text{peak}}$, the time of maximum moment rate in the empirical STF, in place of $T_{95}$. Blue crosses show $T_{\text{peak}}$ for every earthquake in the full SCARDEC and U.S. Geological Survey catalog, and filled blue circles show the median $T_{\text{peak}}$ in each magnitude bin, with the fitted relationship $T_{\text{peak}} = 0.0044 \times 10^{0.5M_{\text{w}}}$. Red crosses show individual final-magnitude convergence-time estimates, $t_{\text{conv}}$, for the combined held-out dataset (validation, test and Chilean dataset), and filled red circles show the median in each magnitude bin. The red line is the fitted relationship $t_{\text{conv}} = 0.0016 \times 10^{0.5M_{\text{w}}}$. Dashed segments extrapolate both relationships beyond the evaluated magnitude ranges. Focal-plane solutions for selected 2025–2026 earthquakes, which are out of distribution with respect to the model dataset, are shown as beachballs at their corresponding locations in the main panel. Times are in seconds, and $M_{\text{w}}$ is the true final moment magnitude. Inset: ratio $t_{\text{conv}}/T_{\text{peak}}$ as a function of magnitude, with individual events (crosses), binned medians (circles), and the fitted trend (line) shown in red. The dashed horizontal line marks unity.

## Table S1.

**Convergence times for 2025–2026 earthquakes with $M_w \geq 6$.** Of 85 total annotated events, 65 converged, the remaining 20 did not converge and were excluded. Columns are: event number, country, origin date (UTC), $M_w$, latitude, longitude, hypocentral depth (km), number of stations available, convergence time (s). The model accepts between 3 and 16 stations per event. For events with #Sta. $> 16$, only 16 stations are used in inference. For events with number of stations $< 3$, the nearest station is duplicated as needed to reach a pool of 3.

| No. | Country | Date | $M_w$ | Lat | Lon | Depth (km) | #Sta. | $t_{\text{conv}}$ (s) |
|---|---|---|---|---|---|---|---|---|
| 1 | Afghanistan | 2025-08-31 | 6.0 | 34.711 | 70.809 | 8 | 1 | 4.25 |
| 2 | El Salvador | 2025-08-23 | 6.0 | 13.060 | −90.434 | 17 | 13 | 4.95 |
| 3 | Greece | 2025-05-13 | 6.0 | 35.237 | 26.995 | 76 | 5 | 2.57 |
| 4 | Indonesia | 2025-09-30 | 6.0 | −7.203 | 114.184 | 19 | 1 | 6.06 |
| 5 | Russia | 2025-09-15 | 6.0 | 52.697 | 160.679 | 15 | 1 | 2.50 |
| 6 | Japan | 2025-10-04 | 6.0 | 37.418 | 141.585 | 45 | 114 | 1.57 |
| 7 | Japan | 2025-05-31 | 6.0 | 42.270 | 144.489 | 21 | 72 | 7.27 |
| 8 | Japan | 2025-06-18 | 6.0 | 42.912 | 146.512 | 25 | 20 | 4.32 |
| 9 | Japan | 2025-12-10 | 6.0 | 40.835 | 142.755 | 36 | 66 | 2.69 |
| 10 | Japan | 2026-08-23 | 6.0 | 41.849 | 142.802 | 41 | 67 | 5.07 |
| 11 | Japan | 2025-06-21 | 6.0 | 42.890 | 146.492 | 24 | 22 | 1.80 |
| 12 | USA | 2025-11-27 | 6.0 | 61.570 | −150.751 | 69 | 57 | 1.78 |
| 13 | Chile | 2026-05-31 | 6.0 | −32.829 | −71.890 | 25 | 1 | 6.34 |
| 14 | Taiwan | 2025-12-24 | 6.0 | 22.898 | 121.249 | 8 | 3 | 0.49 |
| 15 | Antigua and Barbuda | 2026-05-16 | 6.0 | 17.423 | −61.288 | 47 | 25 | 4.93 |
| 16 | Chile | 2025-03-06 | 6.0 | −23.340 | −69.064 | 96 | 9 | 3.82 |
| 17 | Tonga | 2025-05-25 | 6.0 | −22.837 | −175.802 | 48 | 1 | 3.45 |
| 18 | Turkey | 2025-10-27 | 6.0 | 39.194 | 28.242 | 8 | 8 | 1.13 |
| 19 | Japan | 2026-07-01 | 6.1 | 40.095 | 142.452 | 40 | 100 | 0.37 |
| 20 | Japan | 2026-07-28 | 6.1 | 32.418 | 130.507 | 0 | 149 | 0.36 |
| 21 | Japan | 2025-12-31 | 6.1 | 40.067 | 142.885 | 32 | 67 | 1.06 |
| 22 | Japan | 2026-03-08 | 6.1 | 39.405 | 143.227 | 17 | 35 | 0.70 |
| 23 | Japan | 2026-06-27 | 6.1 | 40.207 | 142.367 | 41 | 72 | 3.99 |
| 24 | Japan | 2025-12-08 | 6.1 | 40.950 | 143.127 | 19 | 34 | 0.62 |
| 25 | Turkey | 2025-08-10 | 6.1 | 39.371 | 28.017 | 10 | 4 | 0.30 |
| 26 | Chile | 2026-02-12 | 6.1 | −30.768 | −71.423 | 46 | 8 | 4.67 |
| 27 | Japan | 2026-11-06 | 6.1 | 34.968 | 142.118 | 29 | 6 | 4.00 |
| 28 | Japan | 2025-06-01 | 6.1 | 41.715 | 143.718 | 27 | 28 | 4.69 |
| 29 | Russia | 2025-10-03 | 6.1 | 51.627 | 159.908 | 19 | 1 | 3.08 |
| 30 | Japan | 2025-11-09 | 6.1 | 39.480 | 143.520 | 6 | 19 | 0.30 |
| 31 | Japan | 2025-04-02 | 6.1 | 30.979 | 131.522 | 29 | 65 | 6.29 |
| 32 | Russia | 2025-07-29 | 6.1 | 52.650 | 159.579 | 25 | 1 | 1.82 |
| 33 | USA | 2025-03-21 | 6.2 | 51.156 | −176.070 | 17 | 29 | 1.08 |
| 34 | Chile | 2026-03-13 | 6.2 | −28.693 | −71.479 | 24 | 8 | 0.30 |
| 35 | Turkey | 2025-04-23 | 6.2 | 40.834 | 28.190 | 13 | 1 | 4.08 |
| 36 | Japan | 2026-04-26 | 6.2 | 42.670 | 143.075 | 83 | 163 | 5.05 |
| 37 | Japan | 2026-03-02 | 6.2 | 25.355 | 124.893 | 5 | 2 | 0.69 |
| 38 | Greece | 2025-05-22 | 6.2 | 35.892 | 25.916 | 64 | 26 | 0.35 |
| 39 | Indonesia | 2026-03-03 | 6.2 | 2.008 | 96.695 | 18 | 1 | 2.48 |
| 40 | Indonesia | 2026-04-02 | 6.3 | 1.167 | 126.479 | 28 | 1 | 0.67 |
| 41 | USA | 2026-09-03 | 6.3 | 52.163 | −169.344 | 21 | 16 | 1.33 |
| 42 | Mexico | 2026-07-17 | 6.4 | 14.203 | −93.139 | 10 | 2 | 2.29 |
| 43 | Japan | 2026-01-06 | 6.4 | 35.315 | 133.213 | 11 | 186 | 0.35 |
| 44 | Japan | 2026-05-15 | 6.4 | 38.903 | 142.097 | 46 | 129 | 1.20 |
| 45 | Philippines | 2026-06-08 | 6.5 | 5.475 | 125.217 | 75 | 1 | 8.29 |
| 46 | France | 2025-10-27 | 6.5 | 16.542 | −59.557 | 9 | 3 | 3.18 |

| No. | Country | Date | $M_w$ | Lat | Lon | Depth (km) | #Sta. | $t_{conv}$ (s) |
|---|---|---|---|---|---|---|---|---|
| 47 | Norway | 2025-03-10 | 6.5 | 71.176 | −8.173 | 10 | 4 | 1.20 |
| 48 | Taiwan | 2025-12-27 | 6.6 | 24.684 | 122.035 | 63 | 3 | 3.13 |
| 49 | Japan | 2025-12-08 | 6.6 | 40.943 | 143.300 | 15 | 39 | 5.57 |
| 50 | Russia | 2026-06-19 | 6.6 | 52.797 | 160.687 | 14 | 1 | 4.67 |
| 51 | Japan | 2025-01-13 | 6.6 | 31.828 | 131.570 | 36 | 136 | 3.70 |
| 52 | Japan | 2025-11-09 | 6.6 | 39.452 | 143.400 | 14 | 37 | 4.84 |
| 53 | France | 2026-09-25 | 6.7 | −21.313 | 168.554 | 10 | 3 | 5.69 |
| 54 | Japan | 2026-03-26 | 6.7 | 39.443 | 143.302 | 15 | 42 | 4.32 |
| 55 | Japan | 2025-12-12 | 6.9 | 40.900 | 142.965 | 17 | 68 | 10.35 |
| 56 | Tonga | 2025-03-30 | 7.0 | −20.304 | −174.072 | 29 | 1 | 4.82 |
| 57 | USA | 2025-12-06 | 7.0 | 60.313 | −139.541 | 10 | 11 | 7.13 |
| 58 | Japan | 2026-07-28 | 7.1 | 32.625 | 130.678 | 16 | 201 | 9.15 |
| 59 | Russia | 2025-07-20 | 7.4 | 52.830 | 160.682 | 34 | 1 | 13.55 |
| 60 | Japan | 2026-04-20 | 7.4 | 39.971 | 143.059 | 25 | 62 | 9.49 |
| 61 | Philippines | 2025-10-10 | 7.4 | 7.287 | 126.690 | 59 | 1 | 7.92 |
| 62 | Indonesia | 2026-04-01 | 7.4 | 1.093 | 126.235 | 35 | 1 | 13.36 |
| 63 | Myanmar | 2025-03-28 | 7.7 | 22.011 | 95.936 | 10 | 2 | 23.68 |
| 64 | Indonesia | 2026-08-14 | 7.8 | −8.336 | 121.345 | 10 | 1 | 16.98 |
| 65 | Russia | 2025-09-18 | 7.8 | 53.143 | 160.721 | 27 | 1 | 9.44 |